# Stacking order dependence of interfacial spin transmission and spin–orbit torque in CoFeB - $IrO_2$ bilayers

Daigo Takafuji[1], Kohei Ueda[1,2,3, a)], Junichi Shiogai[1,3], Takanori Kida[4], Masayuki Hagiwara[4], and Jobu Matsuno[1,2,3]

[1]*Department of Physics, Graduate School of Science, The University of Osaka, Osaka 560-0043, Japan*

[2]*Center for Spintronics Research Network, Graduate School of Engineering Science, The University of Osaka, Osaka 560-8531, Japan*

[3]*Division of Spintronics Research Network, Institute for Open and Transdisciplinary Research Initiatives, The University of Osaka, Osaka 565-0871, Japan*

[4]*Center for Advanced High Magnetic Field Science, Graduate School of Science, The University of Osaka, Osaka 560-0043, Japan*

# ABSTRACT (< 250 words for APL)

Current-driven spin–orbit torque (SOT) generation in bilayers composed of a ferromagnet and a spin current source is technologically important for realizing magnetic devices with low power consumption. Recently, 5*d* transition metal oxides (TMOs) such as $IrO_2$ have emerged as good spin current sources. For enhancing the performance of the SOT device based on the 5*d* TMOs, it is critical to understand spin transmission at the interface between ferromagnet and spin current source. Here, we report stacking order dependence of the spin transmission and SOT in bilayers using amorphous $IrO_2$ by quantifying the SOT efficiency and the spin mixing conductance $G_{eff}$. Harmonic Hall measurements yield a SOT efficiency of ~0.08 for the $IrO_2$ bottom sample ($IrO_2$-B), whereas the results for the $IrO_2$ top sample ($IrO_2$-T) suggest strong suppression of spin injection from $IrO_2$. The magnetic layer thickness dependence of damping constant, characterized by ferromagnetic resonance, provides $G_{eff} = (34.3 \pm 0.4) \times 10^{14}\ \Omega^{-1}m^{-2}$ for the $IrO_2$-B and $G_{eff} = (2.4 \pm 0.3) \times 10^{14}\ \Omega^{-1}m^{-2}$ for the $IrO_2$-T. The $G_{eff}$ value for $IrO_2$-T, more than one order of magnitude lower than that for $IrO_2$-B, indicates strong suppression of spin transmission, in qualitative agreement with the SOT characterization. The large suppression of interfacial spin transmission for the $IrO_2$-T is likely due to the oxidation of CoFeB surface prior to the $IrO_2$ deposition. These findings provide insight into the stacking order dependence of interfacial spin transmission and SOT, offering guidelines for designing spintronic devices based on 5*d* TMOs.

(247 words)

[a)] kueda@phys.sci.osaka-u.ac.jp

Interfaces that are composed of ferromagnet (FM) and nonmagnet (NM) with strong spin–orbit coupling are a rich playground to explore emergent spin–orbit driven phenomena and the underlying physics [1]. One of the interesting subjects is current-driven spin–orbit torque (SOT) in the NM/FM bilayers, resulting from conversion phenomena from charge current ($J_c$) to spin current ($J_s$) [2,3]. A curious phenomenon of the charge to spin current conversion is bulk spin Hall effect (SHE) [4,5] of NMs such as 5*d* transition metals Pt [6–11], Ta [12–14], and W [15–17]. The SOT efficiency ($\xi_{DL}$), representing strength of the SOT, typically provides a lower value compared to spin Hall angle of NM ($\theta_{SH}$). This fact indicates that the spins are subjected to scattering caused by interfacial effects such as intermixing or disorder at the NM/FM interfaces when the spin current is injected into the neighboring FM layer. The reduction of $\xi_{DL}$ relative to $\theta_{SH}$ is related to the interfacial spin transparency, which depends on the effective spin mixing conductance $G_{eff}$ [8–10]. So far, the reported values of $G_{eff}$ for the metallic NM/FM bilayers vary widely ranging from 3.3 to $35 \times 10^{14}\ \Omega^{-1}m^{-2}$ [18–23]. The estimation of the $G_{eff}$ is crucial in obtaining the high spin transmission and highly-efficient SOT toward the magnetic device application utilizing SOT.

Recently, 5*d* transition metal oxides (TMOs) have emerged as promising spin current source due to their unique electronic structures, where the Fermi level is solely dominated by 5*d* electrons with strong spin–orbit coupling [24]. Efficient SOT generation has been so far reported in the 5*d* TMOs such as $IrO_2$ [25–29], $SrIrO_3$ [30–33] and $WO_2$ [34,35]. Advantages of amorphous $IrO_2$ as a spin current source are its large $\theta_{SH}$, comparable to that of Pt and its high structural tolerance to stacking order [26,27,29].

Recently, we have shown that the SOT generation is weakly dependent on stacking order in bilayers of amorphous $IrO_2$ and $Ni_{81}Fe_{19}$. It suggests that the surface oxidation of the $Ni_{81}Fe_{19}$ layer prior to the $IrO_2$ deposition does not seriously affect the SOT generation. The CoFeB alloys are also a promising candidate FM layer material for the magnetic devices based on amorphous $IrO_2$ [12,15] because of its strong perpendicular magnetic anisotropy [36,37]. However, the influence of interfacial oxidation on SOT remains unclear, although CoFeB is likely sensitive to surface oxidation. This motivates us to investigate SOT and interfacial spin transmission in CoFeB-$IrO_2$ bilayers.

In this letter, we report on the stacking order dependence of the interfacial spin transmission and SOT in bilayers of $Co_{20}Fe_{60}B_{20}$ (CoFeB) and amorphous $IrO_2$ by conducting both SOT and ferromagnetic resonance (FMR) measurements, as illustrated in Fig. 1(a) and (b). Combined measurements of SOT and FMR provide insight into interfacial spin transmission. We find that $G_{eff}$ is substantially reduced when $IrO_2$ is deposited on CoFeB, suggesting that interfacial oxidation during $IrO_2$ deposition suppresses spin transmission. These results highlight the importance of stacking order in designing devices based on $5d$ TMOs with a large SOT and FM with perpendicular magnetic anisotropy.

We prepared two types of samples, consisting of substrate/$IrO_2$ (10)/CoFeB ($t$)/$TiO_x$ (2.5) (denoted as $IrO_2$-B) and substrate/$TiO_x$ (1.5)/CoFeB ($t$)/$IrO_2$ (10) (denoted as $IrO_2$-T) as shown in Fig. 1(c) and (d), where the substrate is a thermally oxidized Si. The numbers in parentheses indicate the layer thickness in nanometers and $t$ is the thickness of CoFeB layer varied from 4 to 15 nm. The ferromagnetic CoFeB alloy shows in-plane magnetic anisotropy. The amorphous $IrO_2$ films were grown by reactive magnetron sputtering of an Ir target with the power of 75 W with working gas pressure of 0.4 Pa at a ratio of Ar : $O_2$ = 8 : 2, as described in our previous study [26,27,29]. In the film growth process for the $IrO_2$-T, the CoFeB surface is exposed to Ar-$O_2$ gas prior to $IrO_2$ deposition, which likely leads to surface oxidation, as illustrated in Fig. 1(d). A similar situation has been reported in the growth of $TaO_x$/CoFeB interface [38]. The $TiO_x$ layers serve to protect the CoFeB surface against oxidation by air for $IrO_2$-B and by the substrate for $IrO_2$-T. Based on our previous study [26,27,29,34], the $TiO_x$ layers neither influence interfacial roughness nor contribute to current shunting. All of the measurements in this study were performed at room temperature.

First, we investigate the stacking order dependence of electrical and magneto transport properties, and SOT. The Hall bar devices with $IrO_2$-B ($t$ = 4 nm) and $IrO_2$-T (4 nm) were patterned by photolithography and Ar milling, where the channel dimensions are 10 μm in width and 30 μm in length between two arms, as illustrated in Fig. 2(a). Ti (5)/Pt (60) contact pads were deposited by sputtering at the ends of channels for electrical measurement. The angle $\phi$ represents the azimuthal angles of the external field ($B_{\mathrm{ext}}$). The Hall resistance ($R_{\mathrm{H}}$) is measured along with $y$-axis. We applied ac current $I_{\mathrm{ac}} = \sqrt{2} I_{\mathrm{rms}} \sin(2\pi f_{\mathrm{ac}} t)$ along with $x$-axis direction, where the $I_{\mathrm{rms}}$ and $f_{\mathrm{ac}}$ denote root-mean-square of current and the current frequency at 13 Hz, respectively. The longitudinal resistance ($R$) of two samples were 991 Ω for $IrO_2$-B and 1152 Ω for $IrO_2$-T, which values were used for estimation of shunting factor of $IrO_2$ and CoFeB layers. Figure 2(b) shows the $R_{\mathrm{H}}$ as a function of the out-of-plane field for $IrO_2$-B, yielding an out-of-plane saturation field $B_{\mathrm{k}}$ = 0.85 T and an anomalous Hall resistance $R_{\mathrm{AHE}}$ = 5.21 Ω.

The corresponding result for the $IrO_2$-T exhibited $B_{\mathrm{k}} = 1.05$ T and $R_{\mathrm{AHE}} = 2.29\ \Omega$. Since the magnetic anisotropy constant ($K$) is given by $K = M_{\mathrm{s}}(\mu_0 M_{\mathrm{s}} - B_{\mathrm{k}})/2$ [39], we estimated $K \sim 7.0 \times 10^4$ J/m$^3$ ($IrO_2$-B) and $K \sim -9.1 \times 10^4$ J/m$^3$ ($IrO_2$-T). Here, $M_{\mathrm{s}}$ represents the saturation magnetization, giving 814 kA/m for $IrO_2$-B and 589 kA/m for $IrO_2$-T measured by a superconducting quantum interference device. The larger $R$ and smaller $M_{\mathrm{s}}$ observed in $IrO_2$-T are consistent with oxidation of CoFeB surface during film growth [27,29]. Taking the $M_{\mathrm{s}}$ of $IrO_2$-B as a reference, the reduction in $M_{\mathrm{s}}$ for $IrO_2$-T corresponds to an equivalent magnetic dead-layer thickness of approximately 1.1 nm, while this estimate does not necessarily represent the actual thickness of the oxidized layer.

To evaluate the dampinglike (DL) and fieldlike (FL) SOT [2], we carried out harmonic Hall measurement as described elsewhere [7,13,14,17,26,27,29,31–34,40]. These SOTs correspond to the DL effective field $B_{\mathrm{DL}} \parallel (s \times m)$ and the FL effective field $B_{\mathrm{FL}} \parallel s$, where $s$ and $m$ represent the direction of accumulated spin polarization and magnetization at the interface, respectively. We adopt the same coordinate system for both stacking orders and take the positive $x$ direction as the reference direction of the charge current. The spin polarization $s$ generated by the bulk SHE in $IrO_2$ is therefore expected to be opposite for the two stacking orders. We measure the $\phi$ dependence on the first and second harmonic resistances ($R_{\mathrm{H}}^{1\omega}$ and $R_{\mathrm{H}}^{2\omega}$) at $B_{\mathrm{ext}}$ varying 0.1–1.5 T. The dependences of $R_{\mathrm{H}}^{1\omega}$ and $R_{\mathrm{H}}^{2\omega}$ on $\phi$ are given as [17,26,27,29,32–34,40],

$$R_H^{1\omega} = R_{PHE} \sin 2\phi \tag{1}$$

$$R_H^{2\omega} = -R_{DL+\nabla T} \cos \phi + R_{FL+Oe}(2\cos^3 \phi - \cos \phi) \tag{2}$$

$$= -(R_{AHE}\frac{B_{DL}}{B_{ext}+B_k} + R_{\nabla T})\cos\phi + 2R_{PHE}\frac{B_{FL}+B_{Oe}}{B_{ext}}(2\cos^3\phi - \cos\phi) \qquad (3)$$

Here, $R_{\mathrm{PHE}}$, $R_{\nabla \mathrm{T}}$, and $B_{\mathrm{Oe}}$ represent planar Hall resistance, thermal-induced second-harmonic resistance such as anomalous Nernst effect [41] or spin Seebeck effect [42], and current-induced Oersted field, respectively. The upper panel of Fig. 2(c) shows the $R_{\mathrm{H}}^{1\omega}$ of $IrO_2$-B as a function of $\phi$, with the curve fitting according to Eq. (1) yielding $R_{\mathrm{PHE}}$ ~ 0.077 Ω at 0.2 and 0.8 T. The $R_{H}^{1\omega}$ of $IrO_2$-T is shown in the upper panel of Fig. 2(d), yielding $R_{\mathrm{PHE}}$ as 0.096 Ω. The $R_{\mathrm{PHE}}$ was found to be the almost constant values at $B_{\mathrm{ext}}$ = 0.1–1.5 T, indicating a sufficient saturation of the magnetization along in-plane direction. The bottom panels of Fig. 2(c) and 2(d) display the $R_{\mathrm{H}}^{2\omega}$ of $IrO_2$-B and $IrO_2$-T respectively, which is well fitted by Eq. (2). The difference in amplitudes of the $R_{\mathrm{H}}^{2\omega}$ depending on the $B_{\mathrm{ext}}$ stems from suppression of SOTs by the $B_{\mathrm{ext}}$. We separated $\phi$ dependence of the DL and FL contributions from $R_{\mathrm{H}}^{2\omega}$ via fitting to estimate $R_{\mathrm{DL}+\nabla \mathrm{T}}$ and $R_{\mathrm{FL+Oe}}$, using Eq. (2), yielding the larger DL contribution than FL contribution. Hereafter, we focus on the DL contribution of each sample since $B_{\mathrm{DL}}$ is significant for the magnetization control compared to the $B_{\mathrm{FL}}$.

We extracted the two SOT effective fields, $B_{\mathrm{DL}}$ and $B_{\mathrm{FL}}$, by analyzing the dependence of $R_{\mathrm{DL}+\nabla \mathrm{T}}$ and $R_{\mathrm{FL+Oe}}$ on $B_{\mathrm{ext}}$. Figure 2(e) shows $R_{\mathrm{DL}+\nabla \mathrm{T}}$ as a function of $1/(B_{\mathrm{ext}} + B_{\mathrm{k}})$ for the $IrO_2$-B and $IrO_2$-T. The slope and the intercept correspond to $B_{\mathrm{DL}}$ and $R_{\nabla \mathrm{T}}$, respectively, according to Eq. (3). The data of $IrO_2$-B exhibits a positive slope, resulting from the $s$ injected from the bottom $IrO_2$ layer. From the linear fit to the data, we determined $B_{\mathrm{DL}}/J = 0.78 \pm 0.01$ mT/($10^{11}$ $\mathrm{Am}^{-2}$). Here, $J$ is current density flowing in the $IrO_2$ layer, with a consideration of the shunting factor calculated through a parallel resistor model based on bilayer structure. In contrast, the $IrO_2$-T exhibits the smaller magnitude of $B_{DL}/J = 0.31 \pm 0.02$ mT/($10^{11}$ $Am^{-2}$) as shown also in Fig. 2(e). If the bulk SHE in $IrO_2$ were the dominant source of the DL-SOT, the sign of $B_{DL}/J$ would be opposite for the two stacking orders. However, $B_{DL}/J$ has the same sign for $IrO_2$-B and $IrO_2$-T, suggesting that spin transmission across the $IrO_2$/CoFeB interface is suppressed in $IrO_2$-T. Such a pronounced stacking order dependence was not observed in $IrO_2$-$Ni_{81}Fe_{19}$ bilayers in our previous study [27]. The positive $B_{DL}/J$ observed in $IrO_2$-T may arise from an additional SOT contribution at the CoFeB/$TiO_x$ interface, possibly due to the interfacial Rashba–Edelstein effect [43,44]. Since we cannot separate this contribution from that of the bulk SHE in $IrO_2$, the SOT efficiency associated with the latter cannot be determined for $IrO_2$-T. Here, we obtained the DL SOT efficiency $\xi_{DL} = 0.078 \pm 0.001$ for the $IrO_2$-B, following an equation [45]:

$$\xi_{DL} = \frac{2eM_s t}{\hbar} \frac{B_{DL}}{J} \tag{4}$$

where $e$ and $\hbar$ represent elementary charge and Dirac constant. The $\xi_{DL}$ for $IrO_2$-B is comparable to the value of 0.10 reported for $IrO_2$-$Ni_{81}Fe_{19}$ bilayers [27]. In contrast to CoFeB, $Ni_{81}Fe_{19}$ exhibits a sizable DL-SOT even in $IrO_2$-T ($\xi_{DL} = 0.076$), suggesting an important role of the choice of FM material.

To further investigate interfacial spin transmission, we evaluate $G_{eff}$ in both bilayers using FMR. The samples were placed on the coplanar waveguide (CPW) and the static field $B_{in}$ was applied in the plane. The rf continuous wave generated from vector network analyzer was injected in the strip line of CPW, inducing the rf magnetic field by Ampere’s law to excite FMR. To enhance signal to noise ratio, the modulation field was applied to the samples by injecting the ac magnetic field. The rf frequency ($f$) varied from 9.0 GHz to 13.0 GHz. Figure 3(a) shows representative FMR absorption signals for $IrO_2$-B ($t$ = 4 nm) (top panel) and for $IrO_2$-T ($t$ = 4 nm) (bottom panel). The raw data were fitted using the derivatives of Lorentzian to extract the resonance field ($B_{res}$) and FMR linewidth ($\Delta B$). Figure 3(b) shows the $f$ as a function of $B_{res}$ for $IrO_2$-B with 4 nm and 8 nm in the top panel and $IrO_2$-T with 4 nm and 8 nm in bottom panel, respectively. The data were well fitted by Kittel equation $f = \gamma/2\pi \sqrt{B\,(B + \mu_0 M_{eff})}$ for the in-plane configuration [46], where the $\gamma$ is the gyromagnetic ratio and the $M_{eff}$ is the effective magnetization. The $\mu_0 M_{eff}$ exhibits 0.96 T for 4 nm and 1.03 T for 8 nm in $IrO_2$-B, while 1.39 T for 4 nm and 1.45 T for 8 nm in $IrO_2$-T. The damping constant ($\alpha$) can be extracted from the $f$ dependence of $\Delta B$ in the formula $\Delta B = \Delta B_0 + 4\pi\alpha f/\gamma$ [47,48], where the zero-frequency linewidth $\Delta B_0$ is typically attributed to sample inhomogeneity [47,48]. As can be seen in Fig. 3(c), the data shows clear linear dependence, yielding $\alpha = (2.99 \pm 0.09) \times 10^{-2}$ for 4 nm and $(1.60 \pm 0.04) \times 10^{-2}$ for 8 nm for $IrO_2$-B, while $\alpha = (6.83 \pm 0.25) \times 10^{-3}$ for 4 nm and $(5.57 \pm 0.28) \times 10^{-3}$ for 8 nm for $IrO_2$-T.

Figure 4(a) shows the extracted values of $\mu_0 M_{eff}$ as a function of $t$ for $IrO_2$-B and $IrO_2$-T. The $\mu_0 M_{eff}$ has little dependence on $t$ in the both samples and the larger value of ~1.5 T for $IrO_2$-T in comparison to ~1.0 T for $IrO_2$-B. Using the values of $M_s$ and $\mu_0 M_{eff}$ for the 4-nm-thick CoFeB layers, we obtained $K \sim 2.6 \times 10^4$ J/m$^3$ for $IrO_2$-B and $K \sim -1.9 \times 10^5$ J/m$^3$ for $IrO_2$-T through $K = M_s(\mu_0 M_s - \mu_0 M_{eff})/2$ [39]. The trend of $K$ between the $IrO_2$-B and $IrO_2$-T is consistent with that estimated from the Hall measurement [Fig. 2(b)], although the absolute values differ between the two measurements. The stacking order dependence of $K$ is more pronounced than that observed in $IrO_2$-$Ni_{81}Fe_{19}$ bilayers in our previous study [27], reinforcing the consistency with the SOT characterization [Fig. 2]. Figure 4(b) shows the dependence of $\alpha$ on $1/t$ for $IrO_2$-B and $IrO_2$-T. For both stacking orders, $\alpha$ increases with $1/t$. Assuming that this thickness dependence arises from spin pumping from the FM into the NM layer, we estimate $G_{\text{eff}}$ using the following equation [49]:

$$\alpha = \alpha_0 + G_{\text{eff}} \frac{\gamma \hbar^2}{2e^2 M_{\text{s}} t} \qquad (5).$$

Here, $\alpha_0$ represents the intrinsic damping constant in the bulk limit. Linear fits to the data yield $G_{\text{eff}} = (34.3 \pm 0.4) \times 10^{14}\ \Omega^{-1}\text{m}^{-2}$ for $IrO_2$-B and $G_{\text{eff}} = (2.4 \pm 0.3) \times 10^{14}\ \Omega^{-1}\text{m}^{-2}$ for $IrO_2$-T. The $G_{\text{eff}}$ value for $IrO_2$-B is more than one order of magnitude larger than that for $IrO_2$-T, consistent with the SOT characterization in Fig. 2. However, the negative extrapolated value of $\alpha_0$ for $IrO_2$-B indicates a limitation of the spin-pumping model. Additional contributions to magnetic damping, such as two-magnon scattering [50], may affect the quantitative estimation of $G_{\text{eff}}$.

Finally, we discuss the stark contrast of the SOT generation in $IrO_2$-T between different FM layers. In our previous study on $IrO_2$-$Ni_{81}Fe_{19}$ bilayers, $\xi_{\text{DL}}$ was reported to be 0.076 for $IrO_2$-T, only 24% smaller than that for $IrO_2$-B ($\xi_{\text{DL}} = 0.10$) [27]. Despite the similar values of $\xi_{\text{DL}}$ for the $IrO_2$-B with CoFeB and $Ni_{81}Fe_{19}$, the $IrO_2$-T based on CoFeB largely suppresses the spin injection from the top $IrO_2$ layer. Investigation of X-ray photoelectron spectroscopy and transmission electron microscopy has pointed out a presence of thick oxidation layer in the Fe rich alloys compared to Ni or Ni rich alloys and revealed that Ni tends to form a passivation in the surface, which protects the proceeding of the oxidation [51–53]. Based on these reports, we speculate the large spin scattering at the interface, stemming from the thicker oxidation of CoFeB layer compared to the $Ni_{81}Fe_{19}$ layer. These results suggest that the interfacial oxidation can play a major role in spin scattering of TMO-FM metals bilayers. Thus, our result highlights that the selection of FM materials plays a critical role in the spin transmission for $IrO_2$- T.

In conclusion, we have investigated the stacking order dependence of the SOT and spin transmission at interface by estimating $\xi_{DL}$ and $G_{eff}$ in amorphous $IrO_2$-CoFeB bilayers. Harmonic Hall measurements yield $\xi_{DL} = 0.078 \pm 0.001$ for $IrO_2$-B, whereas the results for $IrO_2$-T suggest strong suppression of spin injection from the $IrO_2$. By conducting FMR measurement, the CoFeB thickness dependence of $\alpha$ yielded $G_{eff} = (34.3 \pm 0.4) \times 10^{14}\ \Omega^{-1}m^{-2}$ for the $IrO_2$-B and $(2.4 \pm 0.3) \times 10^{14}\ \Omega^{-1}m^{-2}$ for the $IrO_2$-T. The much smaller $G_{eff}$ for $IrO_2$-T is consistent with the suppression of spin transmission suggested by the SOT measurements. The large suppression for the $IrO_2$-T is likely due to the oxidation of CoFeB surface during film growth. Moreover, our results highlight the importance of the choice of FM material for SOT generation in $IrO_2$-T. Therefore, our findings provide the further understanding of interfacial spin transport property in FM-5*d* TMOs bilayers, contributing to better guidelines for highly efficient SOT-based spintronic devices.

## ACKNOWLEDGEMENT

The authors thank Y. Shiota and T. Arakawa for technical support on FMR measurement. This work was supported by JSPS KAKENHI (JP22H04478, JP24H01666, JP24K00924, and 26H00667), JST-CREST (JPMJCR1901), and the MEXT “Spintronics Research Network of Japan (Spin-RNJ)”. We acknowledge stimulating discussions at the meeting of the Cooperative Research Project of the Research Institute of Electrical Communication, Tohoku University. This work was partly carried out at the Center for Advanced High Magnetic Field Science in the University of Osaka under the Visiting Researcher’s Program of the Institute for Solid State Physics, the University of Tokyo.

## AUTHOR DECLARATIONS

Conflict of Interest

The authors have no conflicts to disclose.

## AUTHOR CONTRIBUTIONS

D. Takafuji: Data Curation (lead); Formal Analysis (lead); Visualization (equal); Writing/Original Draft Preparation (equal). K. Ueda: Conceptualization (lead); Supervision (lead); Visualization (equal); Writing/Original Draft Preparation (equal). J. Shiogai: Visualization (equal); Writing/Review & Editing (lead). T. Kida: Methodology (supporting); Resources (supporting). M. Hagiwara: Methodology (supporting); Resources (supporting); Writing – review & editing (supporting). J. Matsuno: Supervision (equal); Writing/Review & Editing (equal).

# DATA AVAILABILITY

The data that support the findings of this study are available from the corresponding authors upon reasonable request.

# REFERENCES

1) Y. Otani, M. Shiraishi, A. Oiwa, E. Saitoh, and S. Murakami, Nat. Phys. **13**, 829 (2017).

2) A. Manchon, J. Zelezny, I. Miron, T. Jungwirth, J. Sinova, A. Thiaville, K. Garello, and P. Gambardella, Rev. Mod. Phys. **91**, 035004 (2019).

3) X. Han, X. Wang, C. Wan, G. Yu, and X. Lv, Appl. Phys. Lett. **118**, 120502 (2021).

4) A. Hoffmann, IEEE Trans. Magn. **49**, 5172 (2013).

5) J. Sinova, S. Valenzuela, J. Wunderlich, C. Back, and T. Jungwirth, Rev. Mod. Phys. **87**, 1213 (2015).

6) L. Liu, O. Lee, T. Gudmundsen, D. Ralph, and R. Buhrman, Phys. Rev. Lett. **109**, 096602 (2012).

7) K. Garello, I. M. Miron, C. O. Avci, F. Freimuth, Y. Mokrousov, S. Blugel, S. Auffret, O. Boulle, G. Gaudin, and P. Gambardella, Nat. Nanotechnol. **8**, 587 (2013).

8) C. Pai, Y. Ou, L. Vilela-Leao, D. Ralph, and R. Buhrman, Phys. Rev. B **92**, 064426 (2015).

9) W. Zhang, W. Han, X. Jiang, S. Yang, and S. Parkin, Nat. Phys. **11**, 496 (2015).

10) S. Emori, A. Matyushov, H.-M. Jeon, C. J. Babroski, T. Nan, A. M. Belkessam, J. G. Jones, M. E. McConney, G. J. Brown, B. M. Howe, and N. X. Sun, Appl. Phys. Lett. **112**, 182406 (2018).

11) S. Dutta, S. Panda, A. Markou, C. Felser, E. Lesne, and A. Barman, Adv. Funct. Mater. **35**, 2413194 (2025).

12) L. Liu, C. Pai, Y. Li, H. Tseng, D. Ralph, and R. Buhrman, Science **336**, 555 (2012).

13) J. Kim, J. Sinha, M. Hayashi, M. Yamanouchi, S. Fukami, T. Suzuki, S. Mitani, and H. Ohno, Nat. Mater. **12**, 240 (2013).

14) K. Ueda, M. Mann, P. de Brouwer, D. Bono, and G. Beach, Phys. Rev. B **96**, 064410 (2017).

15) C. Pai, L. Liu, Y. Li, H. Tseng, D. Ralph, and R. Buhrman, Appl. Phys. Lett. **101**, 122404 (2012).

16) J. Liu, T. Ohkubo, S. Mitani, K. Hono, and M. Hayashi, Appl. Phys. Lett. **107**, 232408 (2015).

17) Y. Takeuchi, C. Zhang, A. Okada, H. Sato, S. Fukami, and H. Ohno, Appl. Phys. Lett. **112**, 192408 (2018).

18) A. Conca, B. Heinz, M. Schweizer, S. Keller, E. Papaioannou, and B. Hillebrands, Phys. Rev. B **95**, 174426 (2017).

19) M. Belmeguenai, D. Apalkov, M. Gabor, F. Zighem, G. Feng, and G. Tang, IEEE Trans. Magn. **54**, 2001805 (2018).

20) C. Swindells, A. Hindmarch, A. Gallant, and D. Atkinson, Phys. Rev. B **99**, 064406 (2019).

21) T. Fache, J. Rojas-Sanchez, L. Badie, S. Mangin, and S. Petit-Watelot, Phys. Rev. B **102**, 064425 (2020).

22) Y. You, H. Sakimura, T. Harumoto, Y. Nakamura, J. Shi, C. Song, F. Pan, and K. Ando, AIP Adv. **11**, 035211 (2021).

23) S. Panda, S. Majumder, A. Bhattacharyya, S. Dutta, S. Choudhury, and A. Barman, ACS Appl. Mater. Interfaces **13**, 20875 (2021).

24) H. Chen and D. Yi, APL Mater. **9**, 060908 (2021).

25) A. Bose, J. N. Nelson, X. S. Zhang, P. Jadaun, R. Jain, D. G. Schlom, D. C. Ralph, D. A. Muller, K. M. Shen, and R. A. Buhrman, ACS Appl. Mater. Interfaces **12**, 55411 (2020).

26) K. Ueda, N. Moriuchi, K. Fukushima, T. Kida, M. Hagiwara, and J. Matsuno, Phys. Rev. B **102**, 134432 (2020).

27) K. Ueda, N. Moriuchi, K. Fukushima, T. Kida, M. Hagiwara, and J. Matsuno, Phys. Rev. Appl. **16**, 034039 (2021).

28) M. Patton, D. A. Pharis, G. Gurung, X. Huang, G. Noh, E. Y. Tsymbal, S.-Y. Choi, D. C. Ralph, M. S. Rzchowski, and C.-B. Eom, Adv. Mater. **37**, 2414267 (2025).

29) T. Morimoto, K. Ueda, J. Shiogai, T. Kida, M. Hagiwara, and J. Matsuno, Phys. Rev. Mater. **9**, 054409 (2025).

30) T. Nan, T. J. Anderson, J. Gibbons, K. Hwang, N. Campbell, H. Zhou, Y. Q. Dong, G. Y. Kim, D. F. Shao, T. R. Paudel, N. Reynolds, X. J. Wang, N. X. Sun, E. Y. Tsymbal, S.-Y. Choi, M. S. Rzchowski, Y. B. Kim, D. C. Ralph, and C. B. Eom, Proc. Natl. Acad. Sci. USA **116**, 33 (2019).

31) L. Liu, Q. Qin, W. Lin, C. Li, Q. Xie, S. He, X. Shu, C. Zhou, Z. Lim, J. Yu, W. Lu, M. Li, X. Yan, S. J. Pennycook, and J. Chen, Nat. Nanotechnol. **14**, 939 (2019).

32) S. Hori, K. Ueda, T. Kida, M. Hagiwara, and J. Matsuno, Appl. Phys. Lett. **121**, 022402 (2022).

33) P. Li, S. Channa, X. Li, L. Alahmed, C. Tang, D. Yi, L. Riddiford, J. Wisser, P. P. Balakrishnan, X. Y. Zhen, D. Lu, A. Vailionis, S. X. Wang, and Y. Suzuki, Phys. Rev. Appl. **19**, 024076 (2023).

34) K. Ueda, H. Fujii, T. Kida, M. Hagiwara, and J. Matsuno, APL Mater. **11**, 061125 (2023).

35) Y. Song, Z. Zhang, W. Zhang, H. Lai, Q. Li, F. Liu, Y. Liu, Z. Lu, and R. Xiong, Nano Lett. **25**, 17433 (2025).

36) S. Ikeda, K. Miura, H. Yamamoto, K. Mizunuma, H. D. Gan, M. Endo, S. Kasai, J. Hayakawa, F. Matsukura, and H. Ohno, Nat. Mater. **9**, 721 (2010).

37) M. Cubukcu, O. Boulle, M. Drouard, K. Garello, C. O. Avci, I. M. Miron, J. Langer, B. Ocker, P. Gambardella, and G. Gaudin, Appl. Phys. Lett. **104**, 042406 (2014).

38) G. Yu, L.-T. Chang, M. Akyol, P. Upadhyaya, C. He, X. Li, K. L. Wong, P. K. Amiri, and K. L. Wang, Appl. Phys. Lett. **105**, 102411 (2014).

39) M. Johnson, P. Bloemen, F. den Broeder, and J. de Vries, Rep. Prog. Phys. **59**, 1409 (1996).

40) C. Avci, K. Garello, M. Gabureac, A. Ghosh, A. Fuhrer, S. Alvarado, and P. Gambardella, Phys. Rev. B **90**, 224427 (2014).

41) G. Bauer, E. Saitoh, and B. van Wees, Nat. Mater. **11**, 391 (2012).

42) K. Uchida, S. Takahashi, K. Harii, J. Ieda, W. Koshibae, K. Ando, S. Maekawa, and E. Saitoh, Nature **455**, 778 (2008).

43) G. Choi, J. Ryu, S. Lee, J. Kang, N. Noh, J. Yuk, and B. Park, Adv. Mater. Interfaces **9**, 2201317 (2022).

44) I. Miron, G. Gaudin, S. Auffret, B. Rodmacq, A. Schuhl, S. Pizzini, J. Vogel, and P. Gambardella, Nat. Mater. **9**, 230 (2010).

45) A. Khvalkovskiy, V. Cros, D. Apalkov, V. Nikitin, M. Krounbi, K. Zvezdin, A. Anane, J. Grollier, and A. Fert, Phys. Rev. B **87**, 020402 (2013).

46) C. Kittel, Phys. Rev. **73**, 155 (1948).

47) S. Kalarickal, P. Krivosik, M. Wu, C. Patton, M. Schneider, P. Kabos, T. Silva, and J. Nibarger, J. Appl. Phys. **99**, 093909 (2006).

48) M. Farle, Rep. Prog. Phys. **61**, 755 (1998).

49) Y. Tserkovnyak, A. Brataas, and G. Bauer, Phys. Rev. B **66**, 224403 (2002).

50) L. Zhu, D. Ralph, and R. Buhrman, Phys. Rev. Lett. **123**, 057203 (2019).

51) M. Salou, B. Lescop, S. Rioual, A. Lebon, J. Youssef, and B. Rouvellou, Surf. Sci. **602**, 2901 (2008).

52) P. Poulopoulos, V. Kapaklis, P. Jönsson, E. Papaioannou, A. Delimitis, S. Pappas, D. Trachylis, and C. Politis, Appl. Phys. Lett. **96**, 202503 (2010).

53) H. Dawczak-Debicki, A. Marczynska, A. Rogowska, M. Wachowiak, M. Nowicki, S. Pacanowski, B. Jablonski, W. Kowalski, J. Grembowski, R. Czajka, and L. Smardz, Acta Phys. Pol. A **132**, 1272 (2017).

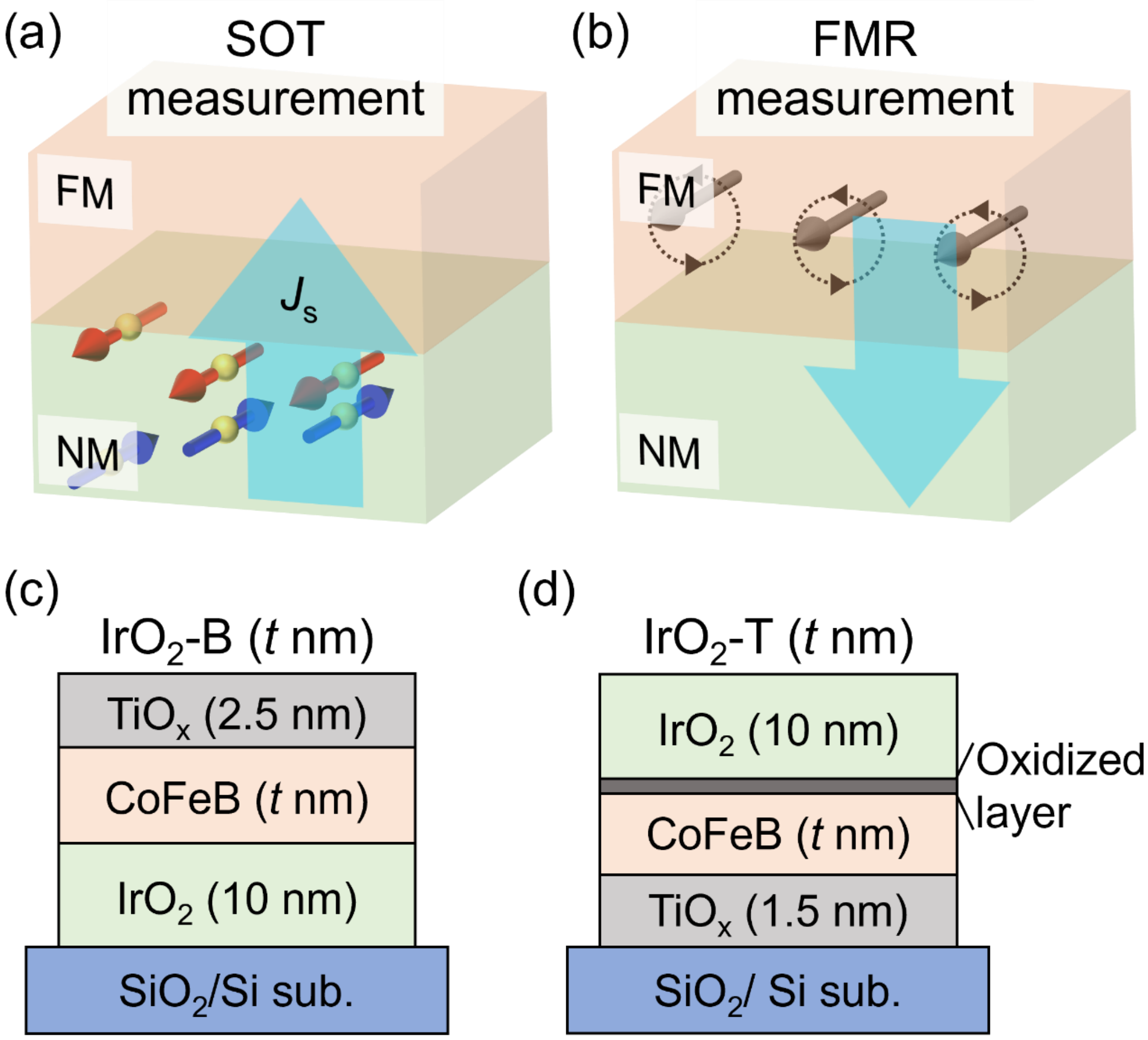

Fig. 1 (single column) (a)(b) Illustration of concepts of (a) spin–orbit torque (SOT) and (b) ferromagnetic resonance (FMR) measurements. Stack structure of the bilayer films represents the $IrO_2$ underneath CoFeB and on CoFeB, labeled as (c) $IrO_2$-B and (d) $IrO_2$-T, respectively. The number in parenthesis indicates thickness of each layer.

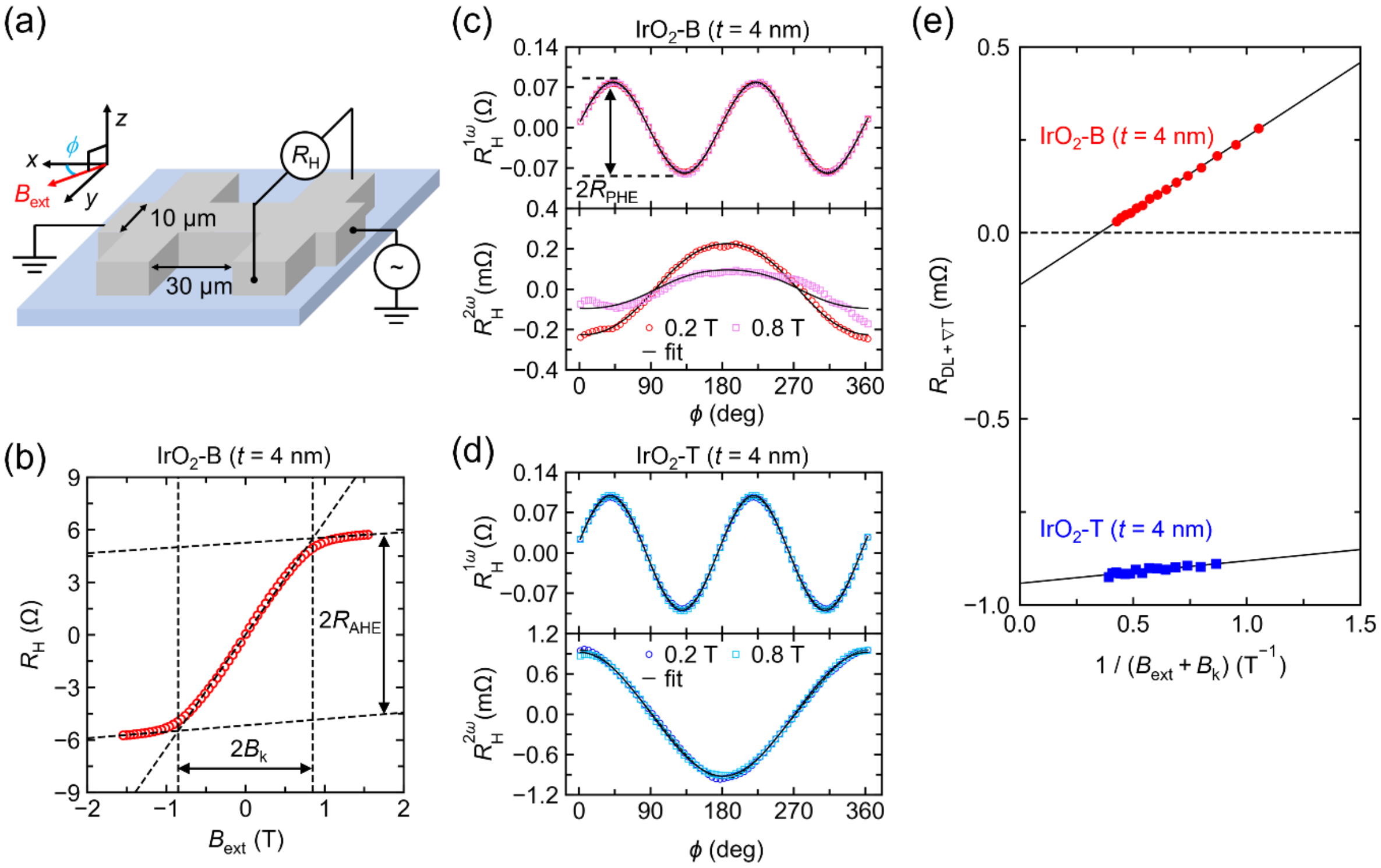

Fig. 2 (double column) (a) Schematic illustration of harmonic Hall measurement. The $\phi$ is the azimuthal angle of the external magnetic field ($B_{ext}$). The amplitude of applied $I_{rms}$ is 1.5 mA for $IrO_2$-B sample and 1.3 mA for $IrO_2$-T sample. The direction of applied ac is parallel to $x$-axis direction and Hall resistance ($R_H$) is detected in the $y$-axis direction. (b) $R_H$ as a function of out-of-plane magnetic field for $IrO_2$-B ($t$ = 4 nm). Saturation field ($B_k$) and anomalous Hall resistance ($R_{AHE}$) are determined. (c)(d) First-harmonic Hall resistance ($R_H^{1\omega}$) and second-harmonic Hall resistance ($R_H^{2\omega}$) with applied $B_{ext}$ = 0.2 and 0.8 T for (c) $IrO_2$-B ($t$ = 4 nm) sample and (d) $IrO_2$-T ($t$ = 4 nm). Solid curves are fitting curves to the data using Eq. (1) for $R_H^{1\omega}$ and Eq. (2) for $R_H^{2\omega}$. (e) Obtained $\mathrm{R}_{DL+\nabla T}$ dependence on $1/ (B_{ext} + B_k)$ for $IrO_2$-B ($t$ = 4 nm) and $IrO_2$-T ($t$ = 4 nm) sample.

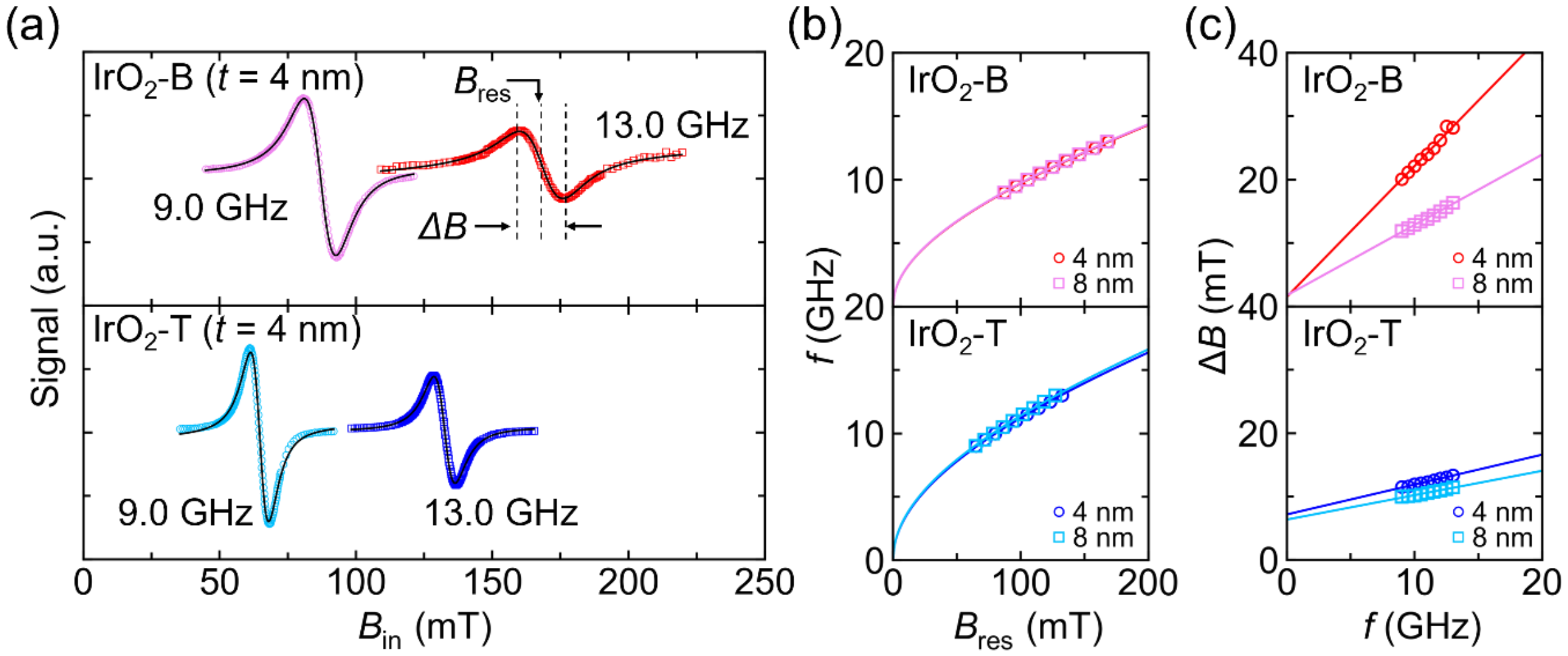

Fig. 3 (double column) (a) FMR spectra of $IrO_2$-B ($t$ = 4 nm) when $f$ = 9.0 (pink) and 13 GHz (red) (top panel) and $IrO_2$-T (4 nm) when $f$ = 9.0 (light blue) and 13 GHz (blue) (bottom panel). Resonance field ($B_{res}$) and FMR linewidth ($\Delta B$) are determined from fitting curves based on Lorentzian function. (b) Frequency ($f$) as a function of $B_{res}$ for $IrO_2$-B and $IrO_2$-T ($t$ = 4, 8 nm). Solid lines are fitting curve on data using Kittel formula. (c) $\Delta B$ dependence on $f$. The solid line indicates the linear fitting.

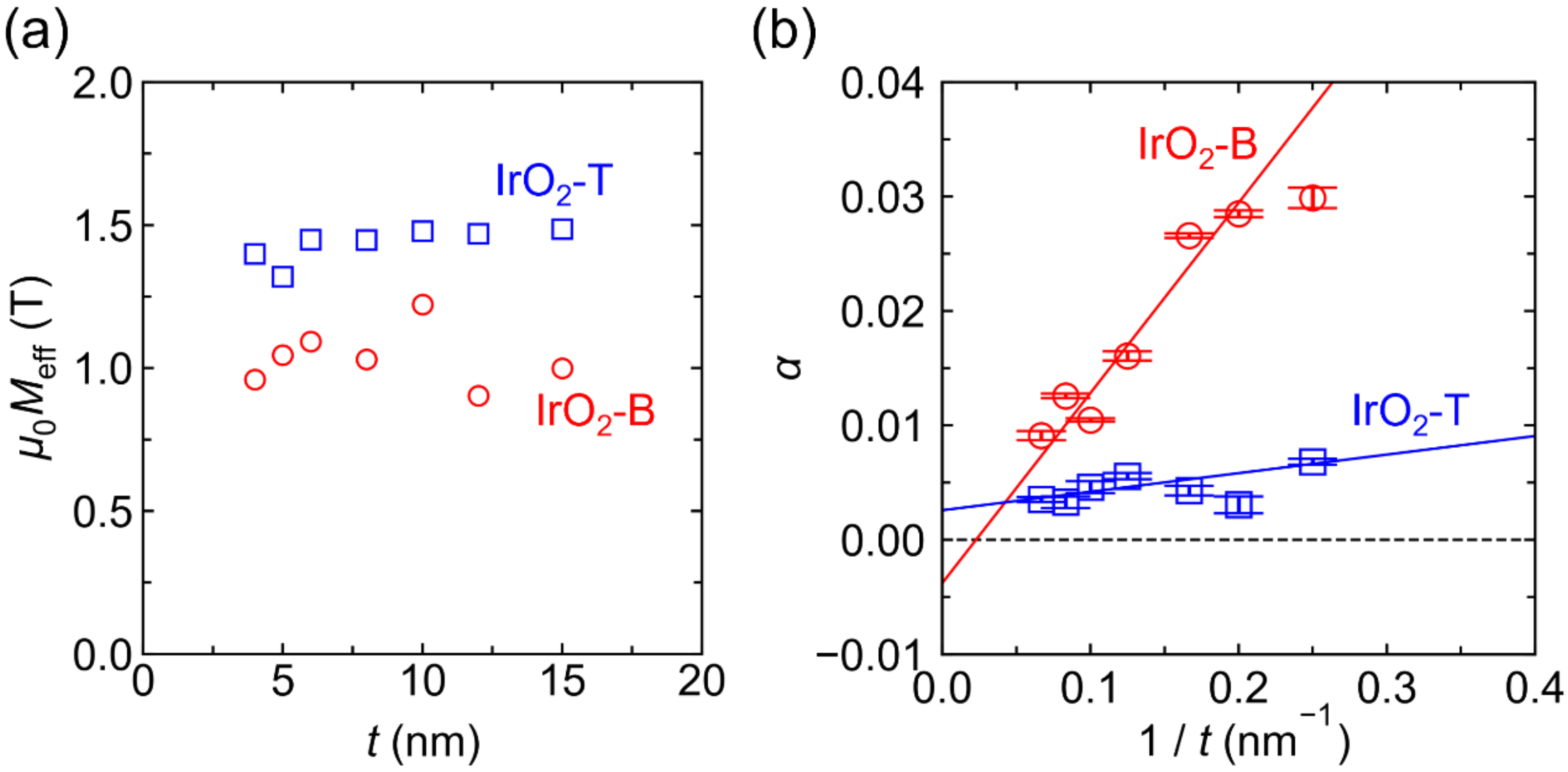

Fig. 4 (single column) (a) Dependence of $\mu_0 M_{eff}$ on $t$ for $IrO_2$-T (blue squares) and $IrO_2$-B (red circles). (b) $\alpha$ are plotted as a function of $1/t$ for $IrO_2$-T (blue squares) and $IrO_2$-B (red circles). Solid lines represent fitting result using Eq. (5).